\documentclass[universe,article,accept,moreauthors]{Definitions/mdpi}
\usepackage{xcolor}

\firstpage{1} 
\pubvolume{12}
\issuenum{12}
\articlenumber{378}
\pubyear{2026}
\copyrightyear{2026}
\externaleditor{Oleg Lunin} 
\datereceived{25 October 2026} 
\daterevised{24 November 2026} 
\dateaccepted{30 November 2026} 
\datepublished{3 December 2026} 

\def\hl{}

\newcommand{\dd}{\mathrm d}
\newcommand{\cF}{\mathcal F}
\newcommand{\VB}{{\mathcal V_{\mathrm{BH}}}}

\Title{Exact Charged Black Holes in Compactified Einstein--Maxwell--Chern--Simons Gravity}

\Author{\hl{Francisco S. N. Lobo} 
 $^{1,2,}$*\orcidA{} and Manuel E. Rodrigues $^{3,4}$\orcidB{}}

\AuthorNames{Francisco S. N. Lobo and Manuel E. Rodrigues}

\address{%
$^{1}$ \quad Instituto de Astrof\'isica e Ci\^encias do Espa\c{c}o, Faculdade de Ci\^encias da Universidade de Lisboa, Edif\'icio C8, Campo Grande, P-1749-016 Lisboa, Portugal\\
$^{2}$ \quad Departamento de F\'isica, Faculdade de Ci\^encias da Universidade de Lisboa, Edif\'icio C8, Campo Grande, P-1749-016 Lisboa, Portugal\\
$^{3}$ \quad Faculdade de F\'isica, Programa de P\'os-Gradua\c{c}\~ao em F\'isica, Universidade Federal do Par\'a, Bel\'em~66075-110,~\hl{Par\'a}
, Brazil; esialg@gmail.com\\
$^{4}$ \quad \textls[-15]{Faculdade de Ci\^encias Exatas e Tecnologia, Universidade Federal do Par\'a, Campus Universit\'ario de Abaetetuba}, Abaetetuba 68440-000, \hl{Par\'a}, Brazil}

\corres{Correspondence: fslobo@ciencias.ulisboa.pt}

\abstract{Electric and magnetic fields can change the size of a compact dimension and excite scalar fields that a black-hole ansatz attempts to hold fixed. We examine these consistency conditions in a five-dimensional Einstein--Maxwell--Chern--Simons theory with a nonminimally coupled scalar. Circle reduction retains the original scalar, the independent radius of the compact direction, and the gauge potential along the circle. Conserved electric displacement charges yield a nonnegative charge potential whose derivatives determine the gauge sources in the radial scalar equations. Together with the scalar potential, this gives explicit conditions for constant-scalar solutions and regular horizon data for nonconstant profiles. The resulting framework accommodates electric and magnetic dilaton branches, a varying-radius Kaluza--Klein dyon with a finite-area extremal limit, and a charge parameterization of the known constant-radius dyonic class at arbitrary classical Chern--Simons coupling. At $\lambda^2=128/27$ in our normalization, an Einstein--Maxwell embedding also gives rotating dyonic Kerr--Newman lifts. We distinguish local horizon regularity from global circle patching and establish agreement of stationary entropy between the five-dimensional nonminimal frame and the reduced Einstein frame. {In all exact backgrounds the original scalar vanishes and the metrics are independent of its nonminimal coupling. These solutions provide reference geometries on which the curvature contribution to the scalar equation can be identified explicitly.}}

 
\begin{document}

\section{Introduction}\label{sec:introduction}

Black holes provide a sensitive test of how an extra dimension appears in lower-dimensional gravity. The~geometry of a compact circle determines both a gauge field and a dynamical radius, while a higher-dimensional gauge potential supplies further electric, magnetic, and~scalar degrees of freedom. Charges can therefore influence the compactification itself. A~lower-dimensional black hole describes a solution of the parent theory only when every retained field satisfies its equation of motion, including fields that are assigned constant values. Circle reduction makes this requirement precise and connects it to the physical interpretation of mass, charge, and~horizon geometry~\cite{OverduinWesson}.

The familiar dilatonic black holes illustrate why the scalar sector matters. Their charge-dependent scalar profiles alter the horizon area and extremal limit, and~a second radial parameter need not identify a regular inner horizon~\cite{GibbonsMaeda,GarfinkleHorowitzStrominger}. Charged Kaluza--Klein black holes display an additional interplay between electric charge, magnetic charge, and~the size of the circle~\cite{GibbonsWiltshire,Rasheed}. The~early stationary spherical solutions of Dobiasch and Maison and of Chodos and Detweiler established the independent role of this radius field~\cite{DobiaschMaison,ChodosDetweiler}; Larsen's rotating family extends the comparison to angular momentum and the thermodynamics of extremal configurations~\cite{Larsen}. These examples motivate a common description in which scalar sourcing and admissible charge assignments can be read directly from the reduced~equations.

A gauge field introduces a further layer of structure. Its component along the circle becomes a scalar that couples the lower-dimensional Maxwell and Kaluza--Klein fields. The~importance of such scalar--gauge interactions is familiar from Einstein--Maxwell--dilaton--axion models~\cite{GaltsovKechkin}. In~five-dimensional supergravity, the~charged rotating solutions of Breckenridge, Myers, Peet, and~Vafa and of Chong, Cveti\v c, L\"u, and~Pope illustrate the distinguished role of the Chern--Simons normalization~\cite{BMPV,ChongEtAl}. The~latter solution belongs to the gauged theory, with~a cosmological term; its ungauged limit provides the comparison relevant to a vanishing potential. Numerical studies away from the supergravity coupling reveal further changes in the rotating solution space~\cite{KunzNavarroLerida}. These asymptotically five-dimensional geometries complement the compact-circle setting, where solution-generating dualities involve both gauge fields and their scalar-dependent mixing~\cite{MizoguchiTomizawa,TomizawaMizoguchi}.

Our purpose is to identify the conditions under which these interacting fields support a consistent black-hole geometry when the parent theory also contains a nonminimally coupled scalar. A~scalar multiplying the Ricci scalar, as~in scalar--tensor gravity~\cite{BransDicke}, is independent of the radius inherited from the higher-dimensional metric. We first separate them through a five-dimensional Einstein-frame transformation, restricted to the domain in which the gravitational coupling is positive and the field map is regular~\cite{FaraoniGunzigNardone}. The~subsequent circle reduction retains this original scalar, the~radion, and~the Wilson-line scalar. Keeping all three makes it possible to determine which charge configurations permit constant scalars and which necessarily require radial~evolution.

The main organizing quantity is a scalar charge potential constructed from the conserved electric displacement charges and magnetic fluxes. Its derivatives reproduce the gauge sources in the radial scalar equations. This provides a direct test of proposed restrictions, a~compact formulation of the spherical boundary-value problem, and~explicit regularity conditions at a nonextremal horizon. The~same equations explain how the two gauge sectors can balance their scalar sources. At~a particular Chern--Simons coupling, this cancellation extends to an Einstein--Maxwell embedding of the kind encountered in circle-reduced supergravity~\cite{CremoniniEtAl}, allowing a rotating Kerr--Newman solution to be \mbox{lifted~consistently.}

The exact backgrounds in Section~\ref{sec:solutions} connect directly to earlier solutions. Gibbons and Wiltshire~\cite{GibbonsWiltshire} classified stationary, spherically symmetric black holes in the circle reduction of five-dimensional vacuum gravity. Rasheed~\cite{Rasheed} constructed the general rotating dyonic vacuum Kaluza--Klein family. Our varying-radius Kaluza--Klein dyon belongs to that established family in its static limit, with~the original five-dimensional Maxwell field switched off. The~single-charge solutions are the Gibbons--Maeda geometries evaluated at the two radion couplings selected by the reduction. One gauge field descends from the metric and the other from the parent Maxwell~potential.

Cremonini~et~al.~\cite{CremoniniEtAl} studied higher-derivative extremality corrections and the weak gravity conjecture in circle-reduced five-dimensional Einstein--Maxwell theory. Their two-derivative backgrounds include the static Kaluza--Klein dyon used here. Their analysis also identifies the Einstein--Maxwell truncation at the minimal-supergravity Chern--Simons normalization. We recover that embedding with our normalizations and use it to lift dyonic Kerr--Newman as a check of the pointwise scalar equations. Matsuno~et~al.~\cite{MatsunoEtAl} constructed constant-circle charged Kaluza--Klein solutions, including the single-centre Reissner--Nordstr\"om base of their \hl{Appendix~A} and its extension to arbitrary Chern--Simons coupling in \hl{Appendix~B}. Section~\ref{sec:solutions} gives the explicit local dictionary between that ansatz and our charge variables. The~unequal-amplitude formulas provide a closed-form parameterization of their scalar balance in conserved reduced~charges.  

The contribution of this work is the derivation and use of the coupled circle-reduced equations with the additional nonminimal scalar retained as an independent field. In~particular, the~fixed-displacement charge potential incorporates the Chern--Simons charge shifts and generates the gauge sources of all three scalar equations. It puts constant-scalar balance, nonextremal horizon data and the compatibility of the known backgrounds with the parent theory in the same set of variables. Every exact background lies on the consistent \(\Phi=0\) branch, where \(\Phi\) is the original five-dimensional scalar. The~radion can still vary. Section~\ref{sec:radial} identifies the curvature term that enters the local response of the original scalar when it is displaced from~zero.

The paper is organized as follows. Section~\ref{sec:reduction} derives the reduced action and identifies the independent fields and couplings. Section~\ref{sec:equations} gives the field equations, conserved charges, and~scalar charge potential. Section~\ref{sec:radial} develops the static radial system, its horizon data, and~the conditions for constant scalars. Section~\ref{sec:solutions} presents the exact solution sectors, their five-dimensional lifts, magnetic circle patching, and~stationary thermodynamics. Section~\ref{sec:conclusion} brings together the physical results and outlines the next steps toward nonconstant original-scalar solutions and their~stability.

We use signatures $(-,+,+,+,+)$ and $(-,+,+,+)$ and set $c=\hbar=k_{\rm B}=1$, where $c$ is the speed of light, $\hbar$ the reduced Planck constant, and~$k_{\rm B}$ Boltzmann's constant. Coordinates are $x^M=(x^\mu,w)$, with~$x^\mu=(t,r,\theta,\phi)$ in spherical charts: $t$ is time, $r$ the areal radius, and~$\theta,\phi$ the polar and azimuthal angles. Capital spacetime indices run over five coordinates and Greek indices over four. Repeated upper and lower indices are summed. Square brackets on indices denote antisymmetrization with unit total weight, for~example \mbox{$X_{[\mu\nu]}=(X_{\mu\nu}-X_{\nu\mu})/2$}. Fields and couplings are expressed in five-dimensional Planck units with $8\pi G_5=1$, using the gauge normalization of the parent action. Here, $G_5$ and $G_4$ denote the five- and four-dimensional Newton constants. The~circle coordinate $w$ has period $L>0$. The~reduced action retains the factor $L$, so $G_4=G_5/L$ when the asymptotic Einstein-frame circle radius is unity. Our curvature convention is
\begin{align*}
R^\alpha{}_{\beta\mu\nu}
=\partial_\mu\Gamma^\alpha_{\nu\beta}-\partial_\nu\Gamma^\alpha_{\mu\beta}
+\Gamma^\alpha_{\mu\gamma}\Gamma^\gamma_{\nu\beta}
-\Gamma^\alpha_{\nu\gamma}\Gamma^\gamma_{\mu\beta},
\end{align*}
where $R_{\beta\nu}=R^\alpha{}_{\beta\alpha\nu}$ and $\Gamma^\alpha_{\mu\nu}$ denotes the Levi--Civita connection coefficients. It gives \mbox{$G^t{}_t=A'/r+(A-1)/r^2$} for the static metric defined below. Primes on radial functions mean differentiation with respect to their displayed radial coordinate; commas indicate partial differentiation with respect to the indicated scalar. A~subscript $h$ denotes evaluation at the event horizon, a~subscript $\infty$ an asymptotic value, and~a subscript $0$ a specified constant background~value.

\section{Circle Reduction of the Parent~Theory}\label{sec:reduction}
\unskip

\subsection{Gravitational Coupling and Independent Circle~Radius}

Let $\Phi$ be the original scalar and let $A^{(5)}_M$ be an Abelian gauge potential, with \mbox{$F^{(5)}_{MN}=\partial_MA^{(5)}_N-\partial_NA^{(5)}_M$}. \hl{The action is} 
~\vspace{-12pt}
\begin{align}
I_5={}&\int\dd^5x\sqrt{-g_5}\left[
\frac12UR_5-\frac12g_5^{MN}\partial_M\Phi\partial_N\Phi-V
\right.\nonumber\\
&\left.\quad-\frac14F^{(5)}_{MN}F^{(5)MN}
-\frac{\lambda}{32}\epsilon_5^{MNPQR}A^{(5)}_M
F^{(5)}_{NP}F^{(5)}_{QR}\right],\label{eq:parent}\\
U(\Phi)&=1-\xi\Phi^2,\qquad V=V(\Phi).
\label{eq:U}
\end{align}
\hl{Here,} 
 $I_5$ denotes the parent action, $g^{(5)}_{MN}$ the original five-dimensional metric, $g_5=\det g^{(5)}_{MN}$ its determinant, and~$R_5$ its Ricci scalar. The~function $U$ is the gravitational coupling, $\xi$ its constant nonminimal-coupling parameter, $V(\Phi)$ the scalar potential, and~$\lambda$ the constant Chern--Simons coefficient. Parent indices in Equation~\eqref{eq:parent} are raised with $g_5^{MN}$, the~inverse original metric. The~covariant volume tensor has $\epsilon^{(5)}_{tr\theta\phi w}=+\sqrt{-g_5}$, hence $\epsilon_5^{tr\theta\phi w}=-1/\sqrt{-g_5}$. Thus the product $\sqrt{-g_5}\epsilon_5^{MNPQR}$ is a metric-independent signed density. The~sign and coefficient in Equation~\eqref{eq:parent} define $\lambda$ throughout. Its quantum level restrictions require additional gauge-group and charge normalizations; we treat the classical~theory.

For $U>0$, introduce the five-dimensional Einstein metric $\bar g_{MN}$ and scalar $\psi$:
\begin{align}
\bar g_{MN}&=U^{2/3}g^{(5)}_{MN},\label{eq:Weyl}\\
\frac{\dd\psi}{\dd\Phi}
&=\left[\frac1U+\frac43\left(\frac{U_{,\Phi}}U\right)^2\right]^{1/2}.
\label{eq:psi}
\end{align}
The inverse function $\Phi(\psi)$ is taken on the chosen connected $U>0$ domain, with~the additive constant in $\psi$ fixed below. A~bar denotes a quantity constructed with $\bar g_{MN}$, including its Ricci scalar $\bar R$ and Levi--Civita derivative $\bar\nabla_M$. After~removing the gravitational total derivative, the~Einstein-frame action has gravitational term $\bar R/2$, scalar kinetic term $-(\bar\nabla\psi)^2/2$, and~\begin{equation}
\begin{gathered}Z(\psi)=U[\Phi(\psi)]^{-1/3},\\ W_5(\psi)=U[\Phi(\psi)]^{-5/3}V[\Phi(\psi)].\end{gathered}
\label{eq:ZW}
\end{equation}
Here, $Z$ is the Einstein-frame Maxwell kinetic coefficient and $W_5$ the transformed scalar potential. Its Maxwell term is
$-Z\bar g^{MP}\bar g^{NQ}F^{(5)}_{MN}F^{(5)}_{PQ}/4$. The~parity-odd density in Equation~\eqref{eq:parent} is unchanged, with~the volume tensor transformed consistently. The~different powers in Equation~\eqref{eq:ZW} follow from two inverse metrics in the Maxwell contraction and none in the~potential.

Write all independent circle-invariant components as
\begin{align}
\bar g_{\mu\nu}^{(5)}
&=e^{-\sigma}g_{\mu\nu}+\kappa^2e^{2\sigma}C_\mu C_\nu,\\
\bar g_{\mu w}^{(5)}&=\kappa e^{2\sigma}C_\mu,\qquad
\bar g_{ww}^{(5)}=e^{2\sigma},\label{eq:KKmetric}\\
A_\mu^{(5)}&=B_\mu+\kappa\chi C_\mu,\qquad
A_w^{(5)}=\chi,\qquad w\sim w+L.
\label{eq:KKgauge}
\end{align}
The metric $g_{\mu\nu}$ is the four-dimensional Einstein metric, and~$g=\det g_{\mu\nu}$. Here, $\sigma$ is the independent radion, $C_\mu$ the Kaluza--Klein potential, $B_\mu$ the invariant Maxwell potential, and~$\chi$ the Wilson-line scalar. The~nonzero constant $\kappa$ fixes the normalization of $C_\mu$. All fields are independent of $w$.

These variables retain every local circle-invariant metric, gauge, and~scalar component. Their variations impose all parent equations in that sector, including the equation for the circle radius. Products and derivatives of invariant fields remain invariant, so they do not source nonzero Fourier modes. This classical reduction is distinct from imposing an additional relation between $\sigma$ and $\Phi$. The~proper circle circumference is $Le^\sigma$ in the five-dimensional Einstein frame and $LU^{-1/3}e^\sigma$ in the original frame. The~boundary $U=0$ is excluded because the field map is singular~there.

\subsection{Explicit Gauge and Parity-Odd~Couplings}

Define\vspace{-7pt}
\begin{align}
F_{\mu\nu}&=\partial_\mu B_\nu-\partial_\nu B_\mu,\label{FMax}\\
H_{\mu\nu}&=\partial_\mu C_\nu-\partial_\nu C_\mu,\label{eq:curvatures}\\
\cF_{\mu\nu}&=F_{\mu\nu}+\kappa\chi H_{\mu\nu}.
\label{eq:horizontal}
\end{align}
The parent curvature components are
\begin{align}
F_{\mu w}^{(5)}&=\partial_\mu\chi,\\
F_{\mu\nu}^{(5)}
&=\cF_{\mu\nu}+\kappa(C_\nu\partial_\mu\chi-C_\mu\partial_\nu\chi).
\label{eq:F5components}
\end{align}
Both $F_{\mu\nu}$ and $H_{\mu\nu}$ satisfy their Bianchi identities. The~horizontal combination instead obeys
\begin{equation}
\nabla_{[\mu}\cF_{\nu\rho]}=\kappa(\partial_{[\mu}\chi)H_{\nu\rho]}.
\label{eq:BianchiHorizontal}
\end{equation}

In four dimensions choose $\epsilon_{tr\theta\phi}=+\sqrt{-g}$, so that $\epsilon^{tr\theta\phi}=-1/\sqrt{-g}$, and~define
\begin{equation}
\widetilde X^{\mu\nu}
=\frac12\epsilon^{\mu\nu\rho\sigma}X_{\rho\sigma},
\qquad \widetilde{\widetilde X}_{\mu\nu}=-X_{\mu\nu}.
\label{eq:dual}
\end{equation}
The tilde denotes this orientation-dependent dual of an antisymmetric rank-two tensor $X_{\mu\nu}$; lower-index dual components are obtained using $g_{\mu\nu}$. All four-dimensional indices are raised with $g^{\mu\nu}$, the~inverse of $g_{\mu\nu}$. With~this convention the complete local reduced \mbox{action is}
\begin{align}
I_4={}&L\int\dd^4x\sqrt{-g}\,\mathcal L_4,\nonumber\\
\mathcal L_4={}&\frac12R-\frac12(\nabla\psi)^2-\frac34(\nabla\sigma)^2
-\frac12\mathcal C(\nabla\chi)^2-W\nonumber\\
&-\frac14k\cF_{\mu\nu}\cF^{\mu\nu}
-\frac14bH_{\mu\nu}H^{\mu\nu}
+\mathcal L_{\rm odd},
\label{eq:action4}
\end{align}
where
\begin{align}
k&=Ze^\sigma,\qquad b=\frac{\kappa^2}{2}e^{3\sigma},\\
\mathcal C&=Ze^{-2\sigma},\qquad W=e^{-\sigma}W_5,
\label{eq:coefficients}\\
\mathcal L_{\rm odd}
=-\frac{\lambda}{16}\big[
&3\chi F_{\mu\nu}\widetilde F^{\mu\nu}
+3\kappa\chi^2F_{\mu\nu}\widetilde H^{\mu\nu}+\kappa^2\chi^3H_{\mu\nu}\widetilde H^{\mu\nu}\big].
\label{eq:Lodd}
\end{align}
The symbols $I_4$ and $\mathcal L_4$ denote the reduced action and its scalar Lagrangian, and~$R$ is the Ricci scalar of $g_{\mu\nu}$. The~functions $k,b$ multiply the two gauge kinetic terms, $\mathcal C$ multiplies the Wilson-line kinetic term, $W$ is the reduced potential, and~$\mathcal L_{\rm odd}$ collects the parity-odd contractions. We use $(\nabla\psi)^2=g^{\mu\nu}\partial_\mu\psi\partial_\nu\psi$, and~similarly for the other~scalars.

The determinant is $\sqrt{-\bar g_5}=e^{-\sigma}\sqrt{-g}$. The~horizontal and vertical inverse-metric factors then give $k$ and $\mathcal C$, while reducing $\bar R/2$ gives $b$ and the radion coefficient $3/4$. Reduction of the last term in Equation~\eqref{eq:parent}, followed by integration by parts on a gauge patch, gives Equation~\eqref{eq:Lodd}. The~terms containing derivatives of $\chi$ contribute twice the direct $A_w^{(5)}$ contribution to the coefficient linear in $\chi$. Keeping only that direct contribution would miss the factor three. One can check the result by differentiating:

\begin{equation}
\frac{\partial\mathcal L_{\rm odd}}{\partial\chi}
=-\frac{3\lambda}{16}\cF_{\mu\nu}\widetilde{\cF}^{\mu\nu}.
\label{eq:oddDerivative}
\end{equation}
For nontrivial magnetic bundles the integrations by parts are local; boundary and overlap terms matter for a global action and for charge~conventions.

On $U>0$ all three scalar kinetic coefficients and both $k,b$ are positive. The~gauge energy is the sum of the positive Maxwell energies of $\sqrt{k}\cF_{\mu\nu}$ and $\sqrt b H_{\mu\nu}$. The~radion $\rho=\sqrt{3/2}\,\sigma$ is canonical, but~a constant rescaling of $\chi$ cannot remove its field-dependent coefficient. No independent axion potential follows from this classical reduction. Large gauge transformations along the circle can identify Wilson-line values with compensating changes of $B_\mu$; an isolated shift of $\chi$ with all other variables fixed is not~assumed.

\section{Field Equations and Scalar Charge~Potential}\label{sec:equations}
\unskip

\subsection{Einstein, Scalar, and~Gauge~Equations}

Let $\nabla_\mu$ denote the Levi--Civita derivative of $g_{\mu\nu}$ and $\Box=\nabla_\mu\nabla^\mu$. For~any antisymmetric tensor $X_{\mu\nu}$ define its Maxwell stress contraction explicitly by
\begin{equation}
\mathcal T_{\mu\nu}[X]
=X_{\mu\alpha}X_\nu{}^\alpha-\frac14g_{\mu\nu}X_{\alpha\beta}X^{\alpha\beta}.
\label{eq:MaxwellStress}
\end{equation}
Writing $G_{\mu\nu}=R_{\mu\nu}-g_{\mu\nu}R/2$, where $R_{\mu\nu}$ is the Ricci tensor, the~Einstein equations are
\begin{align}
G_{\mu\nu}={}&
\partial_\mu\psi\partial_\nu\psi
+\frac32\partial_\mu\sigma\partial_\nu\sigma
+\mathcal C\partial_\mu\chi\partial_\nu\chi\nonumber\\
&-\frac12g_{\mu\nu}
\left[(\nabla\psi)^2+\frac32(\nabla\sigma)^2+\mathcal C(\nabla\chi)^2\right]\nonumber\\
&-g_{\mu\nu}W+k\mathcal T_{\mu\nu}[\cF]+b\mathcal T_{\mu\nu}[H].
\label{eq:Einstein}
\end{align}
The complete right-hand side defines the reduced stress tensor $T_{\mu\nu}$. The~density $\sqrt{-g}\mathcal L_{\rm odd}$ is metric independent and has no stress contribution. The~kinetic signs imply $T_{\mu\nu}\ell^\mu\ell^\nu\ge0$ for every null vector $\ell^\mu$, but~do not establish the strong energy condition or a regular black-hole~interior.

All scalar equations can be written individually:
\begin{align}
\Box\psi={}&W_{,\psi}+\frac12\mathcal C_{,\psi}(\nabla\chi)^2
+\frac14k_{,\psi}\cF_{\mu\nu}\cF^{\mu\nu},
\label{eq:psiEquation}\\
\frac32\Box\sigma={}&W_{,\sigma}
-\mathcal C(\nabla\chi)^2
+\frac14k\cF_{\mu\nu}\cF^{\mu\nu}+\frac34bH_{\mu\nu}H^{\mu\nu},
\label{eq:sigmaEquation}\\
\nabla_\mu(\mathcal C\nabla^\mu\chi)={}&
\frac{\kappa k}{2}\cF_{\mu\nu}H^{\mu\nu}
+\frac{3\lambda}{16}\cF_{\mu\nu}\widetilde{\cF}^{\mu\nu}.
\label{eq:chiEquation}
\end{align}
Here, $\mathcal C_{,\psi}=e^{-2\sigma}Z_{,\psi}$ and $k_{,\psi}=e^\sigma Z_{,\psi}$. The~Wilson-line equation includes both the kinetic mixing source and the Chern--Simons source. A~nonzero Pontryagin contraction alone therefore does not require a nonconstant $\chi$ if those sources~balance.

Define the antisymmetric displacement tensors $\mathcal J_B^{\mu\nu}$ and $\mathcal J_C^{\mu\nu}$ associated with variation of $B_\mu$ and $C_\mu$:
\begin{align}
\mathcal J_B^{\mu\nu}={}&k\cF^{\mu\nu}
+\frac{3\lambda}{4}\chi\widetilde F^{\mu\nu}
+\frac{3\lambda\kappa}{8}\chi^2\widetilde H^{\mu\nu},
\label{eq:JB}\\
\mathcal J_C^{\mu\nu}={}&bH^{\mu\nu}+\kappa\chi k\cF^{\mu\nu}
+\frac{3\lambda\kappa}{8}\chi^2\widetilde F^{\mu\nu}
+\frac{\lambda\kappa^2}{4}\chi^3\widetilde H^{\mu\nu}.
\label{eq:JC}
\end{align}
Then
\begin{equation}
\nabla_\mu\mathcal J_B^{\mu\nu}=0,\qquad
\nabla_\mu\mathcal J_C^{\mu\nu}=0,
\label{eq:gaugeEquations}
\end{equation}
The Bianchi identities are $\nabla_{[\mu}F_{\nu\rho]}=0$ and $\nabla_{[\mu}H_{\nu\rho]}=0$. Equations~\eqref{eq:Einstein}--\eqref{eq:gaugeEquations} retain the full local circle-invariant~dynamics.

\subsection{Conserved Charges and Electric First~Integrals}

Use a static spherical metric, with~$\dd\Omega^2=\dd\theta^2+\sin^2\theta\,\dd\phi^2$,
\begin{equation}
\dd s_4^2=-A(r)e^{2\delta(r)}\dd t^2+\frac{\dd r^2}{A(r)}
+r^2\dd\Omega^2.
\label{eq:staticMetric}
\end{equation}
Here, $A(r)=1-2m(r)/r$, $m(r)$ is the geometric mass function, and~$\delta(r)$ is the redshift function fixing the normalization of time. The~sphere at radius $r$ has area $4\pi r^2$. The~nonzero gauge components are
\begin{equation}
\begin{gathered}F_{tr}=e^\delta E,\quad F_{\theta\phi}=p\sin\theta,\\ H_{tr}=e^\delta D,\quad H_{\theta\phi}=P\sin\theta .\end{gathered}
\label{eq:radialGauge}
\end{equation}
Here, $E(r),D(r)$ are the signed electric amplitudes measured in an orthonormal static frame in the exterior $A>0$, and~$p,P$ are constant magnetic fluxes normalized by
\mbox{$p=(4\pi)^{-1}\int F_{\theta\phi}\dd\theta\dd\phi$} and similarly for $P$. Northern-patch potentials have $B_\phi=p(1-\cos\theta)$ and $C_\phi=P(1-\cos\theta)$. Thus all signs follow directly from $F_{\mu\nu}$ and $H_{\mu\nu}$, rather than a separate magnetic-potential~convention.

The conserved electric quantities are
\begin{equation}
q_1=r^2e^\delta\mathcal J_B^{rt},\qquad
q_2=r^2e^\delta\mathcal J_C^{rt}.
\label{eq:electricCharges}
\end{equation}
They are displacement charges; the fluxes of $F^{rt}$ and $H^{rt}$ alone generally vary with the scalars. This distinction is important in Chern--Simons theories~\cite{Marolf}. The~normalization omits the common factor $4\pi L$ of the corresponding action-normalized fluxes. Physical comparisons fix the asymptotic Wilson-line representative and gauge~convention.

At fixed displacement charges $q_1,q_2$ and magnetic fluxes $p,P$, define the shifted electric charge combinations $u,v$ and the horizontal magnetic amplitude $h_m$:
\begin{align}
u&=q_1-\frac{3\lambda}{4}\chi p
-\frac{3\lambda\kappa}{8}\chi^2P,\\
v&=q_2-\kappa\chi q_1+\frac{3\lambda\kappa}{8}\chi^2p
+\frac{\lambda\kappa^2}{8}\chi^3P,\label{eq:uv}\\
h_m&=p+\kappa\chi P .
\label{eq:hm}
\end{align}
Solving the two electric equations gives
\begin{equation}
D=\frac{v}{br^2},\qquad
E+\kappa\chi D=\frac{u}{kr^2}.
\label{eq:firstIntegrals}
\end{equation}
The nonnegative charge potential is
\begin{equation}
\VB(\psi,\sigma,\chi;q_1,q_2,p,P)
=\frac12\left(\frac{u^2}{k}+\frac{v^2}{b}+kh_m^2+bP^2\right).
\label{eq:chargePotential}
\end{equation}
Its gauge energy density is $\VB/r^4$, and~$\VB$ has dimensions of length squared in geometric radial units. The~first two terms are electric contributions and the last two are magnetic contributions. Electric terms divide by the kinetic coefficient, while magnetic terms multiply it. Charge-dependent scalar potentials of this kind organize radial evolution and horizon stabilization in the black-hole literature~\cite{FerraraGibbonsKallosh,GoldsteinEtAl}. A~critical point is a necessary scalar balance for a regular constant-scalar extremal solution; interpreting it as an attractor additionally requires the appropriate perturbative stability conditions. Neither supersymmetry nor an attractor property is assumed~here.

Differentiating Equation~\eqref{eq:chargePotential} at fixed $q_1,q_2,p,P$ reproduces the gauge sources of the scalar equations, multiplied by $r^4$. The~explicit invariant checks are
\begin{align}
\cF_{\mu\nu}\cF^{\mu\nu}
&=2\left(\frac{h_m^2}{r^4}-(E+\kappa\chi D)^2\right),\\
H_{\mu\nu}H^{\mu\nu}&=2(P^2/r^4-D^2),\label{eq:radialInvariants}\\
\cF_{\mu\nu}H^{\mu\nu}
&=2\left(\frac{h_mP}{r^4}-(E+\kappa\chi D)D\right),\\
\cF_{\mu\nu}\widetilde{\cF}^{\mu\nu}
&=-\frac{4h_m}{r^2}(E+\kappa\chi D).
\label{eq:radialOdd}
\end{align}
The last sign follows from Equation~\eqref{eq:dual}.

\section{Radial Dynamics and Admissible~Restrictions}\label{sec:radial}

For static radial scalars define the nonnegative kinetic combination $\mathcal T$ and radial differential operator $\mathfrak D$:
\begin{equation}
\mathcal T=\psi'^2+\frac32\sigma'^2+\mathcal C\chi'^2,
\qquad
\mathfrak D X=\frac{e^{-\delta}}{r^2}(r^2Ae^\delta X')'.
\label{eq:radialOperators}
\end{equation}
Here, $X(r)$ in $\mathfrak D X$ is any scalar function of radius. The~operator $\mathfrak D$ is the scalar d'Alembertian restricted to a static radial function. The~complete independent radial system is
\begin{align}
m'&=\frac{r^2}{2}\left(\frac A2\mathcal T+W+\frac{\VB}{r^4}\right),
\label{eq:mass}\\
\delta'&=\frac r2\mathcal T,\label{eq:delta}\\
\mathfrak D\psi&=W_{,\psi}+\frac{\VB_{,\psi}}{r^4}
+\frac A2\mathcal C_{,\psi}\chi'^2,\label{eq:radialPsi}\\
\frac32\mathfrak D\sigma&=W_{,\sigma}+\frac{\VB_{,\sigma}}{r^4}
-A\mathcal C\chi'^2,\label{eq:radialSigma}\\
\frac{e^{-\delta}}{r^2}(r^2Ae^\delta\mathcal C\chi')'
&=\frac{\VB_{,\chi}}{r^4}.
\label{eq:radialChi}
\end{align}
The $\mathcal C$-derivative terms are essential: they would be lost by treating all three scalars as independent canonical fields. There is no $W_{,\chi}$ because $W$ is independent of $\chi$. Equation~\eqref{eq:firstIntegrals} reconstruct the electric~fields.

For the adopted $e^{2\delta}$ convention,
\begin{equation}
G^r{}_r-G^t{}_t=\frac{2A\delta'}r
=T^r{}_r-T^t{}_t=A\mathcal T .
\label{eq:EinsteinDifference}
\end{equation}
This fixes the positive sign of $\delta'$. With~$\delta(\infty)=0$ it implies $\delta(r)\le0$ in a smooth asymptotically flat exterior. One nonconstant scalar suffices to source the lapse. Conversely, setting $\delta=0$ on an interval with $r>0$ forces all static radial scalar gradients to vanish. This local constraint is not a general no-hair theorem. The~angular Einstein equation follows from the other equations in a regular radial domain and provides an independent residual~check.

Let $r_h>0$ be the areal radius of a nonextremal outer horizon, with~$A_h=0$, $A'_h>0$, and~finite fields. Thus $A'_h=(\dd A/\dd r)_{r_h}$ and $m_h=m(r_h)$; the same evaluation convention applies to the scalars, kinetic coefficients, and~potentials. Regular radial derivatives obey

\begin{align}
m_h&=\frac{r_h}{2},\qquad
A'_h=\frac{1-r_h^2W_h-\VB_h/r_h^2}{r_h},
\label{eq:horizonA}\\
A'_h\psi'_h&=W_{,\psi}|_h+\frac{\VB_{,\psi}|_h}{r_h^4},\\
\frac32 A'_h\sigma'_h&=W_{,\sigma}|_h+\frac{\VB_{,\sigma}|_h}{r_h^4},\label{eq:horizonScalars}\\
A'_h\mathcal C_h\chi'_h&=\frac{\VB_{,\chi}|_h}{r_h^4}.
\end{align}
Terms proportional to $A\chi'^2$ vanish at a horizon with finite derivatives. The~additive constant in $\delta$ is fixed by the asymptotic time normalization, not by an independent horizon~condition.

Asymptotic flatness with finite scalar limits requires $W_\infty=0$, $W_{,\psi}|_\infty=W_{,\sigma}|_\infty=0$, $m\to M$, and~$\delta\to0$. A~regular compactification also needs finite $e^{\sigma_\infty}$ and $U(\Phi_\infty)>0$. Massless scalar directions may have $1/r$ tails, while massive falloffs depend on the Hessian of $W$. The~limiting value $M=\lim_{r\to\infty}m(r)$ is the geometric Arnowitt--Deser--Misner (ADM) mass, corresponding to physical energy $M/G_4$ in the stated asymptotic normalization. Horizon regularity can relate asymptotic scalar charges to the gauge charges and~mass.

For constant scalars the equations must hold at every radius, hence
\begin{equation}
W_{,\psi}=W_{,\sigma}=0,\qquad
\VB_{,\psi}=\VB_{,\sigma}=\VB_{,\chi}=0.
\label{eq:constantConditions}
\end{equation}
Denote the charge potential and scalar potential at those fixed scalar values by $\VB_0$ and $W_0$. Only under these conditions does the metric take the form
\begin{equation}
A=1-\frac{2M}r+\frac{\VB_0}{r^2}-\frac{W_0}{3}r^2,\qquad \delta=0.
\label{eq:conditionalRN}
\end{equation}
Potential extrema alone do not freeze scalars that are sourced by gauge fields. Similarly, identifying two scalars or imposing proportional gradients requires checking the discarded scalar equation, including the kinetic-coefficient~derivatives.

For all explicit branches below impose
\begin{equation}
\psi(\Phi=0)=0,\qquad V(0)=V_{,\Phi}(0)=0.
\label{eq:vacuum}
\end{equation}
The field fixed here is the original scalar \(\Phi\) of
Equation~\eqref{eq:parent}, whose Einstein-frame representative is \(\psi\).
Equation~\eqref{eq:psi} gives \((\dd\psi/\dd\Phi)_0=1\), so
\(\Phi=0\) and \(\psi=0\) specify the same branch. The~geometric
radion \(\sigma\), which controls the proper circle circumference,
and the Wilson-line scalar \(\chi=A_w^{(5)}\) are separate degrees
of freedom. Since \(U(0)=1\), \(Z_{,\psi}(0)=0\) and
\(W_{,\psi}|_{\psi=0}=0\), the~\(\psi\) equation is identically
satisfied on this branch for arbitrary remaining fields. In~particular, it allows the varying radion of the single-charge
dilatonic solutions and of the generic Kaluza--Klein dyon.
The background equations on this branch are independent of
\(\xi\) for a potential satisfying Equation~\eqref{eq:vacuum}.

The physical role of \(\xi\) can be read directly from the parent
scalar equation,
\begin{equation}
 \Box_5\Phi=V_{,\Phi}+\xi R_5\Phi ,
 \qquad \Box_5=g_5^{MN}\nabla^{(5)}_M\nabla^{(5)}_N ,
 \label{eq:parentScalar}
\end{equation}
where \(\nabla^{(5)}\) is the derivative associated with the
original five-dimensional metric. For~a twice differentiable
potential, the~derivative of the local source on the right-hand
side with respect to \(\Phi\), at~fixed background curvature,
is \(V_{,\Phi\Phi}(0)+\xi R_5|_{\Phi=0}\).
The trace of the five-dimensional Einstein equation on this
branch gives
\begin{equation}
 R_5\big|_{\Phi=0}
 =\frac16 F^{(5)}_{MN}F^{(5)MN}\big|_{\Phi=0}.
 \label{eq:parentTraceVacuum}
\end{equation}
Indeed, the~Einstein trace is \(-3R_5/2\), the~Maxwell trace
is \(-F^{(5)}_{MN}F^{(5)MN}/4\), and~the Chern--Simons
density contributes no metric stress. Since the explicit branches
also have \(\chi=0\), the~parent Maxwell invariant is
\(e^{2\sigma}F_{\mu\nu}F^{\mu\nu}\). Thus the Ricci-scalar
contribution vanishes in the vacuum Kaluza--Klein dyon, despite
its nonzero Kaluza--Klein charges. In~the constant-scalar
Maxwell dyons, Equations~\eqref{eq:constantDyonFields} and
\eqref{eq:parentTraceVacuum} give
\(R_5=(p^2-e^2)/(3r^4)\). The~contribution therefore vanishes
for equal Maxwell amplitudes and can have either sign for unequal
amplitudes. This identifies a physical distinction among exact
backgrounds that are all independent of \(\xi\). The~local
coefficient alone supplies no existence or stability criterion
for a solution with nonzero \(\Phi\).

\section{Exact Solutions and Further Black-Hole~Branches}\label{sec:solutions}
\unskip

\subsection{Electric and Magnetic Dilatonic Branches in Both~Sectors}

With $\psi=\chi=0$, either gauge field can be retained alone provided it is purely electric or purely magnetic. There are two distinct Einstein--Maxwell--dilaton sectors:
\begin{equation}
\mathcal L=\frac12R-\frac12(\nabla\rho)^2
-\frac14e^{\gamma\rho}\mathcal G_{\mu\nu}\mathcal G^{\mu\nu},
\qquad \rho=\sqrt{\frac32}\sigma ,
\label{eq:EMD}
\end{equation}
with
\begin{align}
H_{\mu\nu}=0:\quad&
\mathcal G_{\mu\nu}=F_{\mu\nu},\qquad \gamma=\sqrt{2/3},
\nonumber\\
F_{\mu\nu}=0:\quad&
\mathcal G_{\mu\nu}=\frac{\kappa}{\sqrt2}H_{\mu\nu},
\qquad \gamma=\sqrt6 .
\label{eq:twoEMD}
\end{align}
Here, $\rho$ is the canonically normalized radion, $\gamma$ its exponential gauge-coupling constant, and~$\mathcal G_{\mu\nu}$ the retained, normalized gauge curvature. The~factor $\kappa/\sqrt2$ in the second line is fixed by $b$, rather than an independent convention for the charges. The~usual Gibbons--Maeda dilaton parameter $a_{\rm GM}$ and conventional dilaton $\varphi$, defined in the convention with scalar term $-2(\nabla\varphi)^2$ and gauge factor $e^{-2a_{\rm GM}\varphi}$ inside a Lagrangian whose curvature coefficient is unity, are related to our exponent and canonical radion by $a_{\rm GM}=\gamma/\sqrt2$ and $\varphi=-\rho/\sqrt2$, after~rescaling the retained gauge curvature by $1/\sqrt2$ \cite{LogesNoumiShiu}. Thus the second sector is the vacuum five-dimensional Kaluza--Klein branch, whereas the first descends from the five-dimensional Maxwell~field.

Use a radial coordinate $x$ that is not an areal radius, and~two length parameters \mbox{$r_+>r_->0$}. In~this subsection these parameters label radial surfaces in the $x$ coordinate; they are not the areal horizon radii used for the constant-scalar metrics. Define the dimensionless function $h(x)$ and exponents $\eta_\gamma,\zeta_\gamma$ by
\begin{equation}
h=1-\frac{r_-}{x},\quad
\eta_\gamma=\frac{2-\gamma^2}{2+\gamma^2},\quad
\zeta_\gamma=\frac{2\gamma^2}{2+\gamma^2}.
\label{eq:EMDpowers}
\end{equation}
For either value of $\gamma$, the~metric is
\begin{align}
\dd s_4^2&=-f_\gamma(x)\dd t^2+\frac{\dd x^2}{f_\gamma(x)}
+\mathcal R_\gamma(x)^2\dd\Omega^2,\label{eq:EMDmetric}\\
f_\gamma&=\left(1-\frac{r_+}{x}\right)h^{\eta_\gamma},
\qquad
\mathcal R_\gamma^2=x^2h^{\zeta_\gamma}.
\label{eq:EMDfunctions}
\end{align}
Here, $f_\gamma$ is the radial metric function and $\mathcal R_\gamma$ is the areal radius, so the symmetry spheres have area $4\pi\mathcal R_\gamma^2$. The~electric branch has
\begin{equation}
\rho_{\rm e}=-\frac{2\gamma}{2+\gamma^2}\ln h,\qquad
\mathcal G_{tx}=\frac Q{x^2},
\label{eq:EMDelectric}
\end{equation}
whereas the magnetic branch has
\begin{equation}
\rho_{\rm m}=+\frac{2\gamma}{2+\gamma^2}\ln h,\qquad
\mathcal G_{\theta\phi}=Q\sin\theta.
\label{eq:EMDmagnetic}
\end{equation}
The signed constant $Q$ is the electric displacement flux of $\mathcal G_{\mu\nu}$ in the electric branch, or~its magnetic flux in the magnetic branch. With~the displayed scalar asymptotics $\rho_\infty=0$, its magnitude and the geometric mass are
\begin{equation}
Q^2=\frac4{2+\gamma^2}r_+r_-,
\qquad M=\frac12(r_++\eta_\gamma r_-).
\label{eq:EMDcharges}
\end{equation}
The electric Maxwell equation follows from
$\mathcal R_\gamma^2e^{\gamma\rho_{\rm e}}\mathcal G_{tx}=Q$.
The magnetic solution reverses the scalar profile and interchanges electric and magnetic support. Both satisfy the scalar equation
$\Box\rho=(\gamma/4)e^{\gamma\rho}\mathcal G_{\mu\nu}\mathcal G^{\mu\nu}$ and the independent Einstein~equations.

These formulas give four exact branches, not four arbitrary choices of the coupling in the same compactification. For~the Maxwell sector $\eta_\gamma=\zeta_\gamma=1/2$ and $Q^2=3r_+r_-/2$. For~the Kaluza--Klein sector $\eta_\gamma=-1/2$, $\zeta_\gamma=3/2$, and~$Q^2=r_+r_-/2$. The~original scalar remains zero. The~Wilson-line equation is satisfied because the relevant cross contraction and Maxwell Pontryagin contraction~vanish.

The outer horizon $x=r_+$ is regular for $r_+>r_-$; $x=r_-$ is an inner singular surface, not a regular second horizon. In~each branch the formal coincidence $r_+=r_-$ has zero four-dimensional area and a divergent radion. It is therefore not a regular finite-radius extremal compactification. Magnetic Kaluza--Klein lifts must also obey the global circle condition discussed~below.

\subsection{A Kaluza--Klein Dyon with Varying~Radion}

A further exact family carries both charges in the Kaluza--Klein field while $F_{\mu\nu}=0$ and $\psi=\chi=0$. {This is the static member of the known vacuum Kaluza--Klein family~\cite{GibbonsWiltshire,Rasheed}, expressed in the normalization of the reduced action. The~functions \(H_1,H_2\) and \(D_0\) below follow from the static solution in Appendix~A of Ref.~\cite{CremoniniEtAl} under the parameter identification \((x,\mu,\ell_m,\ell_e)\leftrightarrow(r,m,p,q)\), where the symbols on the right are those of that reference.} The parameter $\mu>0$ measures nonextremality, while $\ell_m,\ell_e>2\mu$ are auxiliary length parameters controlling magnetic and electric charge. In~this subsection $x$ is again a nonareal radial coordinate. Define two quadratic functions $H_1,H_2$, a~radial polynomial $D_0$, and~an areal radius $R_0$ by
\begin{align}
H_1(x)&=x^2+(\ell_m-2\mu)x
+\frac{\ell_m(\ell_m-2\mu)(\ell_e-2\mu)}{2(\ell_m+\ell_e)},\\
H_2(x)&=x^2+(\ell_e-2\mu)x
+\frac{\ell_e(\ell_m-2\mu)(\ell_e-2\mu)}{2(\ell_m+\ell_e)},\\
D_0(x)&=x(x-2\mu),\qquad R_0^2(x)=\sqrt{H_1H_2}.
\label{eq:KKdyonFunctions}
\end{align}
The metric and radion are

\begin{align}
\dd s_4^2&=-\frac{D_0}{R_0^2}\dd t^2
+\frac{R_0^2}{D_0}\dd x^2+R_0^2\dd\Omega^2,\\
\sigma&=\frac12\ln\frac{H_2}{H_1}.
\label{eq:KKdyonMetric}
\end{align}
Introduce signed charge parameters $Q_0,P_0$, each with dimensions of length, satisfying
\begin{equation}
Q_0^2=\frac{\ell_e(\ell_e^2-4\mu^2)}{4(\ell_m+\ell_e)},\qquad
P_0^2=\frac{\ell_m(\ell_m^2-4\mu^2)}{4(\ell_m+\ell_e)}.
\label{eq:KKdyonCharges}
\end{equation}
Local potential components are
\begin{equation}
C_t=\frac{Q_0(2x+\ell_m-2\mu)}{\kappa H_2},
\qquad C_\phi=-\frac{2P_0}{\kappa}\cos\theta .
\label{eq:KKdyonPotential}
\end{equation}
The mass parameter is $M=(\ell_m+\ell_e)/4$, the~magnetic flux is $P=2P_0/\kappa$, and~the electric displacement charge is $q_2=\kappa Q_0$. Indeed, $R_0^2 bH^{xt}=q_2$, which directly checks the gauge equation. Substitution into the radion and Einstein equations gives identities for arbitrary $x,\mu,\ell_m,\ell_e$. The~original Maxwell field vanishes identically, so the Chern--Simons term is inactive and $\lambda$ is unrestricted. Its five-dimensional lift is a vacuum gravitational solution with a nontrivial circle~connection.

The event horizon is $x=2\mu$, with~$H_1,H_2>0$ throughout the exterior. With \mbox{$R_h^2=R_0^2(2\mu)$},
\begin{equation}
T_H=\frac{\mu}{2\pi R_h^2},\qquad
S_4=\frac{\pi R_h^2}{G_4}.
\label{eq:KKdyonThermo}
\end{equation}
The temperature $T_H$ is defined with respect to the asymptotically unit-normalized time $t$, and~$S_4$ is the four-dimensional entropy. A~distinction from the single-charge branches is the limit $\mu\to0$ at fixed positive $\ell_m,\ell_e$. Its horizon at $x=0$ has
\begin{equation}
R_h^2=\frac{(\ell_m\ell_e)^{3/2}}{2(\ell_m+\ell_e)}>0,
\qquad \sigma_h=\frac12\ln\frac{\ell_e}{\ell_m}.
\end{equation}
It is a finite-area extremal solution with a finite circle radius. The~global magnetic patching condition still applies. When either charge is removed, this finite-area conclusion no longer~follows.

\subsection{Constant-Scalar Dyons at Arbitrary~Coupling}

Set $\psi=\sigma=\chi=0$, so $k_0=1$ and $b_0=\kappa^2/2$. The~five-dimensional constant-circle ansatz with a Reissner--Nordstr\"om base is already present in Appendices A and B of Ref.~\cite{MatsunoEtAl}. We parameterize that local class directly by the reduced charges and impose the retained scalar equations. This expresses the known constant-circle solutions with unequal Maxwell electric and magnetic amplitudes in a form that can be checked directly against the reduced scalar sources. Let $e,p$ denote the signed Maxwell electric and magnetic amplitudes and $f,g$ the corresponding Kaluza--Klein amplitudes, each with dimensions of length. The~scalar $g$ in this parameterization is a charge amplitude; the determinant $g$ and metric $g_{\mu\nu}$ retain their usual geometric meanings. Write the nonzero field components as
\begin{equation}
\begin{gathered}F_{tr}=\frac e{r^2},\quad F_{\theta\phi}=p\sin\theta,\\ H_{tr}=\frac f{r^2},\quad H_{\theta\phi}=g\sin\theta.\end{gathered}
\label{eq:constantDyonFields}
\end{equation}
The electric displacement charges are $q_1=e$, $q_2=b_0f$, and~the second magnetic charge is $P=g$. The~scalar conditions reduce to two algebraic relations:
\begin{align}
p^2-e^2+3b_0(g^2-f^2)&=0,\label{eq:radionBalance}\\
\kappa(pg-ef)-\frac{3\lambda}{4}ep&=0 .
\label{eq:axionBalance}
\end{align}
The original-scalar condition holds because $Z_{,\psi}(0)=0$. The~first relation balances electric and magnetic radion sources across the sectors; the second balances gauge mixing against the Chern--Simons~source.

For $e^2\ne p^2$ these relations have explicit solutions in terms of the auxiliary charge combinations $\Delta_q,d_q,s_q$:
\begin{align}
\Delta_q&=e^2-p^2,\qquad d_q=\frac{3\lambda ep}{4\kappa},\\
s_q&=\pm\sqrt{d_q^2+\frac{\Delta_q^2}{3b_0}},\label{eq:dyonParameters}\\
f&=\frac{-e d_q+p s_q}{\Delta_q},\qquad
g=\frac{-p d_q+e s_q}{\Delta_q}.
\label{eq:generalDyon}
\end{align}
Both roots are real because $b_0>0$. Direct substitution gives $pg-ef=d_q$ and $g^2-f^2=\Delta_q/(3b_0)$, establishing both scalar equations. {Thus the known constant-circle class admits unequal Maxwell electric and magnetic magnitudes at arbitrary classical \(\lambda\) when the Kaluza--Klein charges supply the compensating sources. Equation~\eqref{eq:generalDyon} gives the charge parameterization of this sector.}

The nonnegative constant $v_0$, with~dimensions of length squared, is the value of $\VB$ on this background. The~complete four-dimensional solution is
\begin{align}
v_0&=\frac{1}{2}\big[e^2+p^2+b_0(f^2+g^2)\big],\label{eq:generalV0}\\
A&=1-\frac{2M}{r}+\frac{v_0}{r^2},\qquad
\delta=0,\\ 
r_{\pm}&=M\pm\sqrt{M^2-v_0}.
\label{eq:generalRN}
\end{align}
{ For $M^2>v_0$ and $M>0$ the solution has a regular event horizon and a stationary inner Cauchy horizon. At~$M^2=v_0$, with~$M>0$, it has a finite-area extremal horizon. It retains the central Reissner--Nordstr\"om curvature singularity. The~presence of an inner horizon in the exact stationary geometry does not imply its nonlinear persistence: mass inflation in perturbed charged black holes is an established warning~\cite{PoissonIsrael}. The~local family has parameters $M,e,p$ and a discrete root choice, at~fixed $\lambda,\kappa$, before~imposing global flux~conditions.}

The local correspondence with Ref.~\cite{MatsunoEtAl} is explicit.
Write the mass and charge scale of its \hl{Appendix~A} 
 as \(m_{\rm M}\)
and \(q_{\rm M}>0\), and~denote its four dimensionless ansatz
parameters by \(\alpha_{\rm M},\beta_{\rm M},\gamma_{\rm M},\delta_{\rm M}\)
and its Chern--Simons coefficient by \(\lambda_{\rm M}\).
If \(L_{\rm M}\) and \(\psi_{\rm M}\) are its fibre scale and
angle, use \(w=L_{\rm M}\psi_{\rm M}/2\) locally and multiply
its Maxwell potential by \(\sqrt2\) to match Equation~\eqref{eq:parent}.
In the sign conventions of the two displayed ans\"atze the map is
\begin{align}
 M&=m_{\rm M},\qquad v_0=q_{\rm M}^2,\qquad
 \lambda=-\sqrt{\frac{128}{27}}\,\lambda_{\rm M},\nonumber\\
 \kappa f&=-\alpha_{\rm M}q_{\rm M},\qquad
 \kappa g=-\beta_{\rm M}q_{\rm M},\qquad
 e=-\sqrt2\,\gamma_{\rm M}q_{\rm M},\qquad
 p=-\sqrt2\,\delta_{\rm M}q_{\rm M}.
 \label{eq:matsunoMap}
\end{align}
The magnetic potentials then agree up to their additive
patch constants. Inserting this dictionary into
Equations~\eqref{eq:radionBalance} and \eqref{eq:generalV0}
reproduces the sum and difference of \mbox{Equations~(7) and (8)}
of Ref.~\cite{MatsunoEtAl}. The~Wilson-line balance
\eqref{eq:axionBalance} becomes its Equation~(B2),
\(3(\alpha_{\rm M}\gamma_{\rm M}-\beta_{\rm M}\delta_{\rm M})
 =4\sqrt3\,\lambda_{\rm M}\gamma_{\rm M}\delta_{\rm M}\).
The dictionary is local. The~circle period and the allowed
magnetic sectors are fixed separately by Equation~\eqref{eq:bundle}.

As simple subfamilies, $p=0$ gives $f=0$, $g^2=e^2/(3b_0)$: electric Maxwell charge is balanced by magnetic Kaluza--Klein charge. Conversely, $e=0$ gives $g=0$, \mbox{$f^2=p^2/(3b_0)$}. These are two-sector charged solutions; only the configurations with $ep\ne0$ are Maxwell~dyons.

The parameterization~\eqref{eq:generalDyon} excludes $\Delta_q=0$, which must be solved separately. For~\mbox{$p=\varepsilon e\ne0$}, where $\varepsilon=\pm1$ is the relative charge sign, a~solution for any $\lambda$ is
\begin{equation}
f=\tau p,\qquad g=-\tau e,\qquad
\tau=-\frac{3\lambda}{8\kappa}.
\label{eq:balancedDyon}
\end{equation}
It satisfies $H_{\mu\nu}=\tau\widetilde F_{\mu\nu}$. Here, $\tau$ is the constant dual-alignment coefficient. When $p=e=q$, where $q$ is their common signed charge amplitude, Equation~\eqref{eq:generalV0} becomes $v_0=q^2(1+9\lambda^2/128)$, recovering the balanced branch. At~$\lambda=0$ the algebraic equations admit further equal-magnitude degeneracies; Equation~\eqref{eq:balancedDyon} is a sufficient branch, not an exhaustive classification of that~limit.

\subsection{Einstein--Maxwell Embedding and Rotating~Dyons}

The dual relation in Equation~\eqref{eq:balancedDyon} can hold for general, not necessarily spherical, Einstein--Maxwell fields if its scalar sources vanish pointwise. With~$\psi=\sigma=\chi=0$ and
\begin{equation}
H_{\mu\nu}=\tau\widetilde F_{\mu\nu},\qquad
\tau=-\frac{3\lambda}{8\kappa},
\label{eq:dualEmbedding}
\end{equation}
the axion equation cancels for arbitrary $F_{\mu\nu}\widetilde F^{\mu\nu}$. The~radion equation is proportional to
$(1-3b_0\tau^2)F_{\mu\nu}F^{\mu\nu}$.
It therefore also vanishes for arbitrary Maxwell invariants precisely at
\begin{equation}
\lambda^2=\frac{128}{27},\qquad
b_0\tau^2=\frac13 .
\label{eq:criticalCoupling}
\end{equation}
At this normalization the gauge equations reduce to the Maxwell equations and their Bianchi identities. The~identity
$\mathcal T_{\mu\nu}[\widetilde F]=\mathcal T_{\mu\nu}[F]$ gives
\begin{equation}
G_{\mu\nu}=\frac43\mathcal T_{\mu\nu}[F],\qquad
\nabla_\mu F^{\mu\nu}=0,\qquad
\nabla_{[\mu}F_{\nu\rho]}=0.
\label{eq:EMembedding}
\end{equation}
Thus every local solution of this normalized Einstein--Maxwell system has a lift in the parent theory. This is an on-shell field-equation embedding; imposing the dual relation in the action before variation would not reproduce these equations. The~normalization agrees, after~field rescaling, with~the known Einstein--Maxwell embedding in circle-reduced minimal supergravity~\cite{CremoniniEtAl}.

A rotating example is the dyonic Kerr--Newman geometry~\cite{NewmanEtAl}. Here, $M$ is the geometric ADM mass, $a$ the rotation length, and~$e,p$ the signed asymptotic Maxwell amplitudes. The~physical angular momentum is $J=Ma/G_4$. The~coordinate $r$ is now the Boyer--Lindquist radial coordinate, which is not an areal radius when $a\ne0$. Define the functions $\Sigma(r,\theta)$ and $\Delta(r)$ by
\begin{equation}
\Sigma=r^2+a^2\cos^2\theta,\qquad
\Delta=r^2-2Mr+a^2+\frac23(e^2+p^2).
\label{eq:KNfunctions}
\end{equation}
Then
\begin{align}
\dd s_4^2={}&-\frac{\Delta}{\Sigma}(\dd t-a\sin^2\theta\,\dd\phi)^2
+\frac{\Sigma}{\Delta}\dd r^2+\Sigma\dd\theta^2\nonumber\\
&+\frac{\sin^2\theta}{\Sigma}
[(r^2+a^2)\dd\phi-a\dd t]^2 .
\label{eq:KNmetric}
\end{align}
The nonzero Maxwell potential components on a local magnetic patch are
\begin{align}
B_t&=\frac{er+pa\cos\theta}{\Sigma},\\
B_\phi&=-\frac{era\sin^2\theta+p(r^2+a^2)\cos\theta}{\Sigma}.
\label{eq:KNpotential}
\end{align}
{ They define $F_{\mu\nu}=2\partial_{[\mu}B_{\nu]}$ by Equation~\eqref{FMax}. An~explicit potential for the second field is}
\begin{align}
C_t&=\tau\,\frac{pr-ea\cos\theta}{\Sigma},\\
C_\phi&=-\tau\,\frac{pra\sin^2\theta-e(r^2+a^2)\cos\theta}{\Sigma},
\label{eq:KNdualPotential}
\end{align}
whose curvature satisfies Equation~\eqref{eq:dualEmbedding}. The~electric and magnetic amplitudes at infinity are $(e,p)$ for $F_{\mu\nu}$ and $(\tau p,-\tau e)$ for $H_{\mu\nu}$.

For $M>0$, horizons exist when $M^2\ge a^2+2(e^2+p^2)/3$, with~\begin{equation}
r_{\pm}=M\pm\sqrt{M^2-a^2-\frac{2}{3}(e^2+p^2)} .
\label{eq:KNhorizons}
\end{equation}
Strict inequality gives a nonextremal event horizon. Equality is the finite-area extremal limit. As~$a\to0$, these fields reduce to the dual-aligned spherical family, which at the critical coupling allows arbitrary $e,p$, not merely equal magnitudes. Away from that coupling the general static family~\eqref{eq:generalDyon} remains valid, but~this unrestricted rotating embedding is not~implied.

\subsection{Lifts, Global Circle Conditions, and~Entropy}

All branches lift using the component relations~\eqref{eq:KKmetric} and \eqref{eq:KKgauge}, followed by $g^{(5)}_{MN}=U^{-2/3}\bar g^{(5)}_{MN}$. In~the exact branches $U=1$. For~a constant-scalar spherical dyon the potentials are locally $B_t=e/r$, $C_t=f/r$, $B_\phi=p(1-\cos\theta)$, and~$C_\phi=g(1-\cos\theta)$. The~horizon generator lifts to
\begin{equation}
\mathcal K=\partial_t-\frac{\kappa f}{r_+}\partial_w .
\label{eq:liftGenerator}
\end{equation}
Ingoing coordinates and a local change of the fibre coordinate remove the electric connection's horizon coordinate pole. The~circle radius and gauge invariants are finite there. For~the rotating solution one uses the horizontal lift of $\partial_t+\Omega_H\partial_\phi$, with~$\Omega_H=a/(r_+^2+a^2)$, and~the local potentials~\eqref{eq:KNpotential}--\eqref{eq:KNdualPotential}.

The five-dimensional Einstein-frame Maxwell equation is
\begin{equation}
\bar\nabla_M(ZF^{(5)MN})
-\frac{3\lambda}{32}\bar\epsilon^{NMPQR}F^{(5)}_{MP}F^{(5)}_{QR}=0.
\label{eq:parentMaxwell}
\end{equation}
For constant scalars its fibre equation is
\begin{equation}
-\frac{\kappa}{2}F_{\mu\nu}H^{\mu\nu}
-\frac{3\lambda}{16}F_{\mu\nu}\widetilde F^{\mu\nu}=0.
\label{eq:fibreCheck}
\end{equation}
Substituting Equation~\eqref{eq:constantDyonFields} gives Equation~\eqref{eq:axionBalance}, and~substituting Equation~\eqref{eq:dualEmbedding} gives \mbox{$\tau=-3\lambda/(8\kappa)$}. Thus the reduced scalar balance is also a direct parent-equation~check.

Global regularity is distinct from local horizon regularity. For~Kaluza--Klein magnetic flux $P$, northern and southern $C_\phi$ differ by $2P$, requiring a circle-coordinate transition. With~$w\sim w+L$, single-valued patching gives
\begin{equation}
\mathfrak n=\frac{4\pi\kappa P}{L}\in\mathbb Z .
\label{eq:bundle}
\end{equation}
For the general static family $P=g$; for Kerr--Newman $P=-\tau e$. The~integer $\mathfrak n$ is the first Chern number of the circle bundle over the symmetry sphere. The~northern and southern potentials are regular local representatives related on their overlap, following the gauge-patching description of magnetic charge~\cite{WuYang}. The~geometric origin of Kaluza--Klein magnetic charge is exemplified by the Gross--Perry and Sorkin monopoles~\cite{GrossPerry,Sorkin}. A~spherical horizon lifts to $S^2\times S^1$ when $\mathfrak n=0$, or~to the corresponding lens-space circle bundle when $\mathfrak n\ne0$, up~to orientation. The~local continuous charge parameters are consequently restricted by global patching at fixed $L$. Maxwell magnetic patching also applies, while its quantum flux lattice depends on the charged states and gauge normalization. These classical solutions do not specify that additional~lattice.

The squashed-horizon black holes of Ishihara and Matsuno supply another exact setting in which a charged five-dimensional horizon and a twisted asymptotic circle must be treated together~\cite{IshiharaMatsuno}. Their role here is to place the bundle and asymptotic conditions in context, rather than to infer global equivalence of distinct~parameterizations.

For a regular static horizon,
\begin{equation}
T_H=\frac{e^{\delta_h}A'_h}{4\pi},\qquad
S_4=\frac{\mathcal A_4}{4G_4},\qquad \mathcal A_4=4\pi r_h^2.
\label{eq:staticThermo}
\end{equation}
Here, $T_H$ is the Hawking temperature, $\mathcal A_4$ the area of a four-dimensional horizon cross-section, and~$S_4$ its entropy. The~horizon surface gravity is $\kappa_{\rm sg}=e^{\delta_h}A'_h/2$, so $T_H=\kappa_{\rm sg}/(2\pi)$; $\kappa_{\rm sg}$ is unrelated to the gauge-normalization constant $\kappa$. The~relation between horizon mechanics, entropy, and~quantum temperature follows the work of Bardeen, Carter, and~Hawking, Bekenstein, and~Hawking~\cite{BardeenCarterHawking,BekensteinEntropy,HawkingRadiation}. For~the nonminimal action, the~stationary entropy follows from the Noether-charge construction~\cite{Wald,IyerWald}. In~the original nonminimal frame it~is
\begin{equation}
S_5=\frac1{4G_5}\int_{\mathcal H_5}U(\Phi)\,\dd\mathcal A_{5,\mathrm J}.
\label{eq:entropy5}
\end{equation}
The surface $\mathcal H_5$ is a spatial three-dimensional cross-section of the five-dimensional Killing horizon; $\dd\mathcal A_{5,\mathrm J}$ is its area element in the original nonminimal metric and $\dd\mathcal A_{5,\mathrm E}$ that in the five-dimensional Einstein metric. The~subscripts $\mathrm J,\mathrm E$ distinguish these two frames. The~horizon-section Weyl factor gives $\dd\mathcal A_{5,\mathrm J}=U^{-1}\dd\mathcal A_{5,\mathrm E}$. The~horizontal area factor $e^{-\sigma}$ and vertical length factor $e^\sigma$ then cancel, yielding the total Einstein-frame horizon area $\mathcal A_{5,\mathrm E}=L\mathcal A_4$ and the entropy equality $S_5=S_4$ whenever the reduction is regular. The~gauge Chern--Simons density has no curvature dependence and does not alter this stationary entropy formula. This agreement is consistent with the behavior of stationary entropy under regular field redefinitions~\cite{JacobsonKangMyers}; it requires a finite, positive conformal factor at the horizon, not a continuation through $U=0$.

For a static constant-scalar dyon, $T_H=(r_+-r_-)/(4\pi r_+^2)$ and $S_4=\pi r_+^2/G_4$. The~dilatonic branches instead have
\begin{equation}
T_H=\frac{h(r_+)^{\eta_\gamma}}{4\pi r_+},\qquad
S_4=\frac{\pi r_+^2 h(r_+)^{\zeta_\gamma}}{G_4}.
\label{eq:EMDthermo}
\end{equation}
Their singular endpoints have different formal temperature behavior: $\eta_\gamma=1/2$ in the Maxwell sector but $-1/2$ in the Kaluza--Klein sector. For~Kerr--Newman,
\begin{equation}
T_H=\frac{r_+-r_-}{4\pi(r_+^2+a^2)},\qquad
S_4=\frac{\pi(r_+^2+a^2)}{G_4}.
\label{eq:KNthermo}
\end{equation}
These are local stationary thermodynamic quantities with fixed asymptotic normalization. For~Kerr--Newman, $\Omega_H=a/(r_+^2+a^2)$ is the horizon angular velocity and $\mathcal A_4=4\pi(r_+^2+a^2)$. A~first law allowing varying asymptotic scalar moduli includes additional scalar-charge contributions~\cite{GibbonsKalloshKol}. Variation of the asymptotic circle length also introduces gravitational tension, the~conserved quantity conjugate to that length in the compactification thermodynamics~\cite{HarmarkObers}. These boundary terms and large-gauge representatives must be specified before comparing thermodynamic~ensembles.

\subsection{Additional Consistency Checks and Limiting~Regimes}

The scalar stationarity conditions must be understood at fixed conserved displacement charges rather than fixed electric field strengths. In~particular, the~nonextremal near-horizon formulas contain $1/A'_h$ and cannot be extrapolated by simply setting $A'_h=0$. For~a smooth extremal horizon with finite scalar derivatives, the~necessary horizon conditions are
\begin{equation}
1-r_h^2W_h-\frac{\VB_h}{r_h^2}=0,\qquad
W_{,\psi}|_h+\frac{\VB_{,\psi}|_h}{r_h^4}=0,
\end{equation}
\begin{equation}
W_{,\sigma}|_h+\frac{\VB_{,\sigma}|_h}{r_h^4}=0,\qquad \VB_{,\chi}|_h=0.
\end{equation}
These are necessary algebraic constraints, not sufficient conditions for an attractor or a globally regular extremal solution. The~scalar perturbation spectrum and the near-horizon expansion must be investigated~separately.

For the dilatonic branches, $\eta_\gamma+\zeta_\gamma=1$ and $\mathcal A_h=4\pi r_+^2(1-r_-/r_+)^{\zeta_\gamma}$. Since $\zeta_\gamma>0$, the~area vanishes in the formal coincident-parameter limit. At~the same time $|\rho_h|$ diverges. The~endpoint is therefore not a smooth finite-circle extremal horizon; this conclusion does not require identifying $x=r_-$ with an inner~horizon.

For the varying-radion Kaluza--Klein dyon, write $N(x)=D_0(x)/R_0^2(x)$. Because~the radial metric is $-N\dd t^2+N^{-1}\dd x^2$, the~nonextremal surface gravity is $\kappa_{\rm sg}=N'(2\mu)/2=\mu/R_h^2$, giving $T_H=\mu/(2\pi R_h^2)$. In~the extremal limit at fixed $\ell_m,\ell_e>0$, the~charge relations give $Q_0^2\to\ell_e^3/[4(\ell_m+\ell_e)]$ and $P_0^2\to\ell_m^3/[4(\ell_m+\ell_e)]$: both charges remain finite and nonzero. This limiting prescription holds auxiliary lengths fixed, not the \mbox{charges~independently.}

\color{black}
\section{Discussion and~Conclusions}\label{sec:conclusion}

Circle compactification ties the existence of a charged black hole to the response of the fields that describe the compact direction. In~the theory considered here, the~original nonminimally coupled scalar, the~radion, and~the Wilson-line scalar remain independent. Separating these fields before reducing the action yields their complete coupled equations on the regular domain $U>0$. The~resulting positive kinetic coefficients and explicitly normalized parity-odd interactions provide a consistent setting in which to compare exact solutions and formulate boundary-value~problems.

The conserved electric displacement charges lead to a nonnegative scalar charge potential. Its derivatives give the electric, magnetic, and~Chern--Simons contributions to the radial scalar sources. This is useful both conceptually and in practice: a constant-scalar ansatz is admissible only when the scalar potential and charge potential satisfy the required stationary conditions. The~radial equations also determine the lapse gradient and the regular horizon derivatives, supplying the data needed to search for solutions with evolving~scalars.

The exact sectors show several ways in which charge and compactification can coexist. Purely electric or purely magnetic support gives dilaton branches in either gauge field, whose extremal endpoints have vanishing four-dimensional area and a divergent radion. The~two-charge Kaluza--Klein dyon has a different outcome: its electric and magnetic contributions can support a finite-area extremal horizon with a finite circle radius. When all scalars are fixed, compensating charges in the two sectors allow unequal Maxwell electric and magnetic amplitudes at arbitrary classical Chern--Simons coupling. The~explicit charge parameterization places this balance within the known constant-circle Reissner--Nordstr\"om class~\cite{MatsunoEtAl}. Together these solutions show why the extremal behavior must be assessed for the full charge~configuration.

At $\lambda^2=128/27$, the~scalar-source cancellation becomes valid pointwise for general Einstein--Maxwell fields. The~resulting on-shell embedding includes dyonic Kerr--Newman geometries and their five-dimensional lifts, connecting the static charge-balance conditions with an established supergravity sector. The~lifts also separate two requirements that are easy to conflate. Local horizon regularity requires a smooth metric and finite field invariants, while magnetic circle patching imposes an independent integer condition on the global geometry. For~a regular reduction, the~stationary entropy agrees between the original nonminimal frame and the four-dimensional Einstein frame, despite their different area~elements.

The relevance of this framework lies in making the admissible scalar restrictions, charge assignments, and~compactification conditions explicit within a single set of equations. The~exact backgrounds furnish reference points for analytic and numerical work, while their contrasting extremal limits help identify which behavior comes from the radion and which could arise from the additional scalar. {All displayed metrics belong to the \(\Phi=\psi=0\) branch and are independent of \(\xi\). The~traced parent equation makes their relevance to the nonminimal theory precise. The~scalar source contains a local curvature contribution \(\xi R_5\), which distinguishes Maxwell backgrounds with unequal amplitudes from the Ricci-flat Kaluza--Klein dyon even though the original scalar vanishes in both.} Comparison of the exact solution sectors are given in Table \ref{table1}.

\begin{table}[H] 
\caption{\hl{Comparison} 
 of the exact solution sectors. All have $\psi=0$.}\label{tab:branches}
\label{table1}

\begin{adjustwidth}{-\extralength}{0cm}
\begin{tabularx}{\fulllength}{m{0.19\linewidth}m{0.20\linewidth}m{0.23\linewidth}m{0.26\linewidth}}
\toprule
\textbf{Sector} & \textbf{Nonconstant Scalars} & \textbf{Extremal Behavior} & \textbf{Additional Conditions}\\\midrule
Single-charge EMD & Radion $\sigma$ & Zero area; divergent radion & Magnetic KK sector requires circle patching\\\midrule
KK dyon & Radion $\sigma$ (generically) & Finite area for two nonzero charges & KK magnetic bundle condition\\\midrule
Constant-scalar dyons & None & Finite-area RN extremal horizon & Algebraic scalar balance and bundle condition\\\midrule
Rotating embedding & None & Finite-area Kerr--Newman extremal horizon & $\lambda^2=128/27$ and bundle condition\\\bottomrule
\end{tabularx}
\end{adjustwidth}
\end{table}

A natural next step is to seek solutions with a nonconstant original scalar and fixed asymptotic circle data. The~horizon conditions derived here can be combined with asymptotic boundary conditions to determine whether such branches exist and whether they connect continuously to the exact backgrounds. Any comparison with scalar--tensor no-hair results must check their assumptions against the potential, the~scalar-dependent gauge coefficient, and~the additional dynamical fields~\cite{SotiriouFaraoni}. For~regular extremal solutions, the~charge potential and Sen's entropy-function framework offer complementary ways to study possible horizon values and near-horizon geometries~\cite{SenEntropyFunction}. Establishing an attractor requires a further analysis of the scalar perturbations around those~values.

Perturbative stability remains a question for future work, particularly for the finite-area extremal branches. A~natural extension is to determine the spectrum of the coupled scalar, gauge and metric perturbations with regular horizon data and fixed asymptotic compactification conditions.

\vspace{6pt}

\authorcontributions{\hl{Conceptualization, F.S.N.L. and M.E.R.; methodology, F.S.N.L. and M.E.R.; software, F.S.N.L. and M.E.R.; validation, F.S.N.L. and M.E.R.; formal analysis, F.S.N.L. and M.E.R.; resources, F.S.N.L.; data curation, F.S.N.L. and M.E.R.; writing---original draft preparation, F.S.N.L. and M.E.R.; writing---review and editing, F.S.N.L. and M.E.R.; visualization, F.S.N.L. and M.E.R.; project administration, F.S.N.L.; funding acquisition, F.S.N.L. and M.E.R. All authors have read and agreed to the published version of the manuscript.}}

\funding{{FSNL acknowledges funding from \hl{the Funda\c{c}\~ao para a Ci\^encia e a Tecnologia (FCT) grant UID/04434/2025, and support from the FCT Scientific Employment Stimulus contract CEECINST/\linebreak  00032/2018. MER thanks Conselho Nacional de Desenvolvimento Cient\'ifico e Tecnol\'ogico (CNPq), Brazil, for~partial financial~support.}}}

\dataavailability{\hl{No new data were created or analyzed in this study. Data sharing is not applicable to this article.}}


\conflictsofinterest{\hl{The authors declare no conflicts of interest.}}

\begin{adjustwidth}{-\extralength}{0cm}

\reftitle{References}

\PublishersNote{}
\end{adjustwidth}


\begin{thebibliography}{99}
\bibitem{OverduinWesson} Overduin, J.M.; Wesson, P.S. Kaluza--Klein gravity.  \textit{Phys. Rep.}  \textbf{1997}, \textit{283}, 303--\hl{378}. [\href{http://dx.doi.org/10.1016/S0370-1573(96)00046-4}{CrossRef}]
\bibitem{GibbonsMaeda} Gibbons, G.W.; Maeda, K.  Black holes and membranes in higher-dimensional theories with dilaton fields.  \textit{Nucl. Phys. B}  \textbf{1988}, \textit{298}, 741--775. [\href{http://dx.doi.org/10.1016/0550-3213(88)90006-5}{CrossRef}]
\bibitem{GarfinkleHorowitzStrominger} Garfinkle, D.; Horowitz, G.T.; Strominger, A.   Charged black holes in string theory. \textit{Phys. Rev. D} \textbf{1991}, \textit{43}, 3140. Erratum in \textit{Phys. Rev. D}  \textbf{1992}, \textit{45}, 3888. \url{https://doi.org/10.1103/PhysRevD.45.3888}. [\href{http://dx.doi.org/10.1103/PhysRevD.43.3140}{CrossRef}] [\href{http://www.ncbi.nlm.nih.gov/pubmed/10013269}{PubMed}]
\bibitem{GibbonsWiltshire} Gibbons, G.W.; Wiltshire, D.L.   Black holes in Kaluza--Klein theory.  \textit{Ann. Phys.}  \textbf{1986}, \textit{167}, 201--223. Erratum in \textit{Ann. Phys.}  \textbf{1987}, \textit{176},~393. \url{https://doi.org/10.1016/0003-4916(87)90008-X}. [\href{http://dx.doi.org/10.1016/S0003-4916(86)80012-4}{CrossRef}]
\bibitem{Rasheed} Rasheed, D.  The rotating dyonic black holes of Kaluza--Klein theory.  \textit{Nucl. Phys. B} \textbf{1995}, \textit{454}, 379--401. [\href{http://dx.doi.org/10.1016/0550-3213(95)00396-A}{CrossRef}]
\bibitem{DobiaschMaison} Dobiasch, P.; Maison, D. Stationary, spherically symmetric solutions of Jordan's unified theory of gravity and electromagnetism.  \textit{Gen. Relativ. Gravit.} \textbf{1982}, \textit{14}, 231--242. [\href{http://dx.doi.org/10.1007/BF00756059}{CrossRef}]
\bibitem{ChodosDetweiler} Chodos, A.; Detweiler, S.  Spherically symmetric solutions in five-dimensional general relativity.  \textit{Gen. Relativ. Gravit.} \textbf{1982}, \textit{14}, 879--890. [\href{http://dx.doi.org/10.1007/BF00756803}{CrossRef}]
\bibitem{Larsen} Larsen, F.  Rotating Kaluza--Klein black holes.  \textit{Nucl. Phys. B}  \textbf{2000}, \textit{575}, 211--230. [\href{http://dx.doi.org/10.1016/S0550-3213(00)00064-X}{CrossRef}]
\bibitem{GaltsovKechkin} Gal'tsov, D.V.; Kechkin, O.V.   Ehlers--Harrison-type transformations in dilaton--axion gravity.  \textit{Phys. Rev. D}  \textbf{1994}, \textit{50}, 7394--7399. [\href{http://dx.doi.org/10.1103/PhysRevD.50.7394}{CrossRef}] [\href{http://www.ncbi.nlm.nih.gov/pubmed/10017722}{PubMed}]
\bibitem{BMPV} Breckenridge, J.C.; Myers, R.C.; Peet, A.W.; Vafa, C.  D-branes and spinning black holes.  \textit{Phys. Lett. B} \textbf{1997}, \textit{391}, 93--98. [\href{http://dx.doi.org/10.1016/S0370-2693(96)01460-8}{CrossRef}]
\bibitem{ChongEtAl} Chong, Z.-W.; Cvetič, M.; L\"u, H.; Pope, C.N.   General nonextremal rotating black holes in minimal five-dimensional gauged supergravity. \textit{Phys. Rev. Lett.} \textbf{2005}, \textit{95}, 161301. [\href{http://dx.doi.org/10.1103/PhysRevLett.95.161301}{CrossRef}] [\href{http://www.ncbi.nlm.nih.gov/pubmed/16241780}{PubMed}]
\bibitem{KunzNavarroLerida} Kunz, J.; Navarro-L\'erida, F.  $D=5$ Einstein--Maxwell--Chern--Simons black holes. \textit{Phys. Rev. Lett.} \textbf{2006}, \textit{96}, 081101. [\href{http://dx.doi.org/10.1103/PhysRevLett.96.081101}{CrossRef}] [\href{http://www.ncbi.nlm.nih.gov/pubmed/16606162}{PubMed}]
\bibitem{MizoguchiTomizawa} Mizoguchi, S.; Tomizawa, S.   New approach to solution generation using $SL(2,\mathbb R)$ duality of a dimensionally reduced space in five-dimensional minimal supergravity and new black holes. \textit{Phys. Rev. D}  \textbf{2011}, \textit{84}, 104009. [\href{http://dx.doi.org/10.1103/PhysRevD.84.104009}{CrossRef}]
\bibitem{TomizawaMizoguchi} Tomizawa, S.; Mizoguchi, S.   General Kaluza--Klein black holes with all six independent charges in five-dimensional minimal supergravity. \textit{Phys. Rev. D}  \textbf{2013}, \textit{87}, 024027. [\href{http://dx.doi.org/10.1103/PhysRevD.87.024027}{CrossRef}]
\bibitem{BransDicke} Brans, C.; Dicke, R.H.   Mach's principle and a relativistic theory of gravitation. \textit{Phys. Rev.} \textbf{1961}, \textit{124}, 925--935. [\href{http://dx.doi.org/10.1103/PhysRev.124.925}{CrossRef}]
\bibitem{FaraoniGunzigNardone} Faraoni, V.; Gunzig, E.; Nardone, P.  Conformal transformations in classical gravitational theories and in cosmology.  \textit{Fundam.  Cosm. Phys.} \textbf{1999}, \textit{20}, 12. [\href{http://dx.doi.org/10.48550/arXiv.gr-qc/9811047}{CrossRef}]
\bibitem{CremoniniEtAl} Cremonini, S.; Jones, C.R.T.; Liu, J.T.; McPeak, B.; Tang, Y.   NUT charge weak gravity conjecture from dimensional reduction. \textit{Phys. Rev. D}  \textbf{2021}, \textit{103}, 106011. [\href{http://dx.doi.org/10.1103/PhysRevD.103.106011}{CrossRef}]
\bibitem{MatsunoEtAl} Matsuno, K.; Ishihara, H.; Kimura, M.; Tatsuoka, T.   Charged rotating Kaluza--Klein multiblack holes and multiblack strings in five-dimensional Einstein--Maxwell theory. \textit{Phys. Rev. D}  \textbf{2012}, \textit{86}, 104054. [\href{http://dx.doi.org/10.1103/PhysRevD.86.104054}{CrossRef}]
\bibitem{Marolf} Marolf, D.   Chern--Simons terms and the three notions of charge. \textit{arXiv} \textbf{2000}. [\href{http://dx.doi.org/10.48550/arXiv.hep-th/0006117}{CrossRef}]
\bibitem{FerraraGibbonsKallosh} Ferrara, S.; Gibbons, G.W.; Kallosh, R.   Black holes and critical points in moduli space. \textit{Nucl. Phys. B}  \textbf{1997}, \textit{500}, 75--93. [\href{http://dx.doi.org/10.1016/S0550-3213(97)00324-6}{CrossRef}]
\bibitem{GoldsteinEtAl} Goldstein, K.; Iizuka, N.; Jena, R.P.; Trivedi, S.P.  Non-supersymmetric attractors. \textit{Phys. Rev. D} \textbf{2005}, \textbf{72}, 124021. [\href{http://dx.doi.org/10.1103/PhysRevD.72.124021}{CrossRef}]
\bibitem{LogesNoumiShiu} Loges, G.J.; Noumi, T.; Shiu, G.  Thermodynamics of 4D dilatonic black holes and the weak gravity conjecture. \textit{Phys. Rev. D} \textbf{2020}, \textit{102}, 046010. [\href{http://dx.doi.org/10.1103/PhysRevD.102.046010}{CrossRef}]
\bibitem{PoissonIsrael} Poisson, E.; Israel, W.  Internal structure of black holes. \textit{Phys. Rev. D} \textbf{1990}, \textit{41}, 1796--1809. [\href{http://dx.doi.org/10.1103/PhysRevD.41.1796}{CrossRef}] [\href{http://www.ncbi.nlm.nih.gov/pubmed/10012548}{PubMed}]
\bibitem{NewmanEtAl} Newman, E.T.; Couch, E.; Chinnapared, K.; Exton, A.; Prakash, A.; Torrence, R. Metric of a rotating, charged mass. \textit{J. Math. Phys.}  \textbf{1965}, \textit{6}, 918--919. [\href{http://dx.doi.org/10.1063/1.1704351}{CrossRef}]
\bibitem{WuYang} Wu, T.T.; Yang, C.N. Concept of nonintegrable phase factors and global formulation of gauge fields. \textit{Phys. Rev. D}  \textbf{1975}, \textit{12}, 3845--3857. [\href{http://dx.doi.org/10.1103/PhysRevD.12.3845}{CrossRef}]
\bibitem{GrossPerry} Gross, D.J.; Perry, M.J.  Magnetic monopoles in Kaluza--Klein theories. \textit{Nucl. Phys. B} \textbf{1983}, \textit{226}, 29--48. [\href{http://dx.doi.org/10.1016/0550-3213(83)90462-5}{CrossRef}]
\bibitem{Sorkin} Sorkin, R.D.  Kaluza--Klein monopole.  \textit{Phys. Rev. Lett.} \textbf{1983}, \textbf{51}, 87. Erratum in \textit{Phys. Rev. Lett.}  \textbf{1985}, \textit{54}, 86. \url{https://doi.org/10.1103/PhysRevLett.54.86}. [\href{http://dx.doi.org/10.1103/PhysRevLett.51.87}{CrossRef}]
\bibitem{IshiharaMatsuno} Ishihara, H.; Matsuno, K.   Kaluza--Klein black holes with squashed horizons. \textit{Prog. Theor. Phys. } \textbf{2006}, \textit{116}, 417--422. [\href{http://dx.doi.org/10.1143/PTP.116.417}{CrossRef}]
\bibitem{BardeenCarterHawking} Bardeen, J.M.; Carter, B.; Hawking, S.W.  The four laws of black hole mechanics. \textit{Commun. Math. Phys.}  \textbf{1973}, \textit{31}, 161--170. [\href{http://dx.doi.org/10.1007/BF01645742}{CrossRef}]
\bibitem{BekensteinEntropy} Bekenstein, J.D.   Black holes and entropy. \textit{Phys. Rev. D}  \textbf{1973},  \textit{7}, 2333. [\href{http://dx.doi.org/10.1103/PhysRevD.7.2333}{CrossRef}]
\bibitem{HawkingRadiation} Hawking, S.W.   Particle creation by black holes.  \textit{Commun. Math. Phys.}  \textbf{1975}, \textit{43}, 199. Erratum in \textit{Commun. Math. Phys.} \textbf{1976}, \textit{46}, 206. \url{https://doi.org/10.1007/BF01608497}. [\href{http://dx.doi.org/10.1007/BF02345020}{CrossRef}]
\bibitem{Wald} Wald, R.M.  Black hole entropy is the Noether charge. \textit{Phys. Rev. D}  \textbf{1993}, \textit{48}, R3427--R3431. [\href{http://dx.doi.org/10.1103/PhysRevD.48.R3427}{CrossRef}] [\href{http://www.ncbi.nlm.nih.gov/pubmed/10016675}{PubMed}]
\bibitem{IyerWald} Iyer, V.; Wald, R.M.   Some properties of the Noether charge and a proposal for dynamical black hole entropy. \textit{Phys. Rev. D}  \textbf{1994}, \textit{50}, 846--864. [\href{http://dx.doi.org/10.1103/PhysRevD.50.846}{CrossRef}] [\href{http://www.ncbi.nlm.nih.gov/pubmed/10017782}{PubMed}]
\bibitem{JacobsonKangMyers} Jacobson, T.; Kang, G.; Myers, R.C.   On black hole entropy.  \textit{Phys. Rev. D}  \textbf{1994}, \textit{49}, 6587. [\href{http://dx.doi.org/10.1103/PhysRevD.49.6587}{CrossRef}] [\href{http://www.ncbi.nlm.nih.gov/pubmed/10016984}{PubMed}]
\bibitem{GibbonsKalloshKol} Gibbons, G.; Kallosh, R.; Kol, B.   Moduli, scalar charges, and the first law of black hole thermodynamics. \textit{Phys. Rev. Lett.} \textbf{1996}, \textit{77}, 4992--4995. [\href{http://dx.doi.org/10.1103/PhysRevLett.77.4992}{CrossRef}] [\href{http://www.ncbi.nlm.nih.gov/pubmed/10062688}{PubMed}]
\bibitem{HarmarkObers} Harmark, T.; Obers, N.A.   General definition of gravitational tension. \textit{J. High Energy Phys.}  \textbf{2004}, \textit{5}, 43. [\href{http://dx.doi.org/10.1088/1126-6708/2004/05/043}{CrossRef}]
\bibitem{SotiriouFaraoni} Sotiriou, T.P.; Faraoni, V.  Black holes in scalar-tensor gravity. \textit{Phys. Rev. Lett. } \textbf{2012}, \textit{108}, 081103. [\href{http://dx.doi.org/10.1103/PhysRevLett.108.081103}{CrossRef}] [\href{http://www.ncbi.nlm.nih.gov/pubmed/22463512}{PubMed}]
\bibitem{SenEntropyFunction} Sen, A.   Black hole entropy function and the attractor mechanism in higher derivative gravity. \textit{J. High Energy Phys.} \textbf{2005}, \textit{09}, 038. [\href{http://dx.doi.org/10.1088/1126-6708/2005/09/038}{CrossRef}]
\end{thebibliography}
\end{document}